\pdfoutput=1
\documentclass[letterpaper,twocolumn,10pt]{article}
\usepackage{usenix-2020-09}
\usepackage{amsmath,amssymb}
\usepackage[ruled,vlined,linesnumbered]{algorithm2e}
\usepackage{graphicx}
\usepackage{booktabs}
\usepackage{subcaption}
\usepackage{xspace}
\usepackage{listings}
\usepackage{inconsolata}

\lstdefinestyle{rivelapi}{
  language=C++,
  morekeywords={__device__},
  emph={StreamSession},
  basicstyle=\ttfamily\fontsize{7.5}{9.0}\selectfont,
  keywordstyle=\bfseries\color{NavyBlue},
  emphstyle=\bfseries\color{RoyalPurple},
  commentstyle=\color[RGB]{0,128,60},
  stringstyle=\color{Blue},
  backgroundcolor=\color{gray!5},
  numbers=left,
  numberstyle=\scriptsize\color{black},
  numbersep=8pt,
  xleftmargin=1.4em,
  framexleftmargin=3pt,
  framesep=2.5pt,
  frame=single,
  rulecolor=\color{black!35},
  columns=fullflexible,
  keepspaces=true,
  showstringspaces=false,
  aboveskip=1pt,
  belowskip=2pt,
  lineskip=0.8pt
}

\makeatletter
\renewcommand\section{\@startsection{section}{1}{\z@}%
  {-1.0ex plus -0.3ex minus -0.2ex}%
  {0.9ex plus 0.2ex}%
  {\reset@font\large\bfseries}}
\renewcommand\subsection{\@startsection{subsection}{2}{\z@}%
  {-0.9ex plus -0.3ex minus -0.2ex}%
  {0.6ex plus 0.2ex}%
  {\normalfont\large\bfseries}}
\renewenvironment{abstract}{%
  \par\noindent\makebox[\columnwidth][c]{\large\bfseries Abstract}\par
  \nobreak\vspace{2pt}\noindent\ignorespaces
}{\par\vspace{2pt}}
\let\rivel@thebibliography\thebibliography
\renewcommand{\thebibliography}[1]{%
  \rivel@thebibliography{#1}%
  \setlength{\itemsep}{1pt}%
  \setlength{\parsep}{0pt}}
\g@addto@macro{\UrlBreaks}{\UrlOrds}
\def\@maketitle{\newpage
 \begin{center}%
  {\Large\bf \@title \par}%
  \vskip 0.18in
  {\normalsize
   \lineskip .4em
   \begin{tabular}[t]{c}\@author
   \end{tabular}\par}%
 \end{center}%
 \vskip 0.16in
}
\makeatother

\graphicspath{{figures/}}
\newcommand{\sys}{\textsc{Rivus}\xspace}
\newcommand{\para}[1]{\par\vspace{2pt}\noindent\textbf{#1}\hspace{5pt}\ignorespaces}

\newcommand{\squishlist}{
   \begin{list}{$\bullet$}
    { \setlength{\itemsep}{0pt}      \setlength{\parsep}{3pt}
      \setlength{\topsep}{3pt}       \setlength{\partopsep}{0pt}
      \setlength{\leftmargin}{3.5mm} \setlength{\labelwidth}{1em}
      \setlength{\labelsep}{0.5em} } }
\newcommand{\squishend}{
    \end{list}  }

\title{\Large\bfseries \sys: Out of HBM? Serving Infinite Remote CPU KV Cache at Local GPU Speed}
  \author{%
    {\normalsize\rm
      Zhuoran Zhu$^{1,2}$, Hao Lin$^{2}$, Yida Wang$^{2}$, Yiming Zhou$^{1,2}$, Quanlu Zhang$^{2}$, Xiuhong Li$^{2}$,}\\
    {\normalsize\rm
      Zhenhua Li$^{1}$, Kangdi Chen$^{2}$, Jinming Ma$^{2}$, Chenghao Zhou$^{2}$, Xu Fu$^{2}$, Jialing Zhang$^{2}$,}\\
    {\normalsize\rm
      Ke Hong$^{1}$, Chao Yu$^{1,3}$, Boxun Li$^{2}$, Guohao Dai$^{4,2}$, Yu Wang$^{1}$}\\[3pt]
    {\normalsize\it
      $^{1}$Tsinghua University \quad $^{2}$Infinigence AI \quad $^{3}$Zhongguancun Academy \quad $^{4}$Shanghai Jiao Tong University}%
  }

\date{}

\begin{document}
\maketitle
\pagestyle{plain}
\thispagestyle{plain}

\begin{abstract}
We present \sys,
    a distributed KV caching framework that serves remote CPU KV cache at near-GPU speed.
\sys achieves this through a sophisticated data plane with three key capabilities: 
(1) eliminating RDMA transfer fragmentation caused by PagedAttention, 
(2) overlapping layer-wise remote transfers with prefill computation, and 
(3) minimizing interference with GPU forward execution.
Consequently,
    when the entire KV cache resides in remote CPU memory instead of local GPU HBM,
    \sys achieves 95.4--99.7\% of local-GPU performance across 16K--128K prefixes and 2K--8K extends (66.7--98.5\% cache hit rate).
To sustain this data plane across a cluster,
    where a single node can handle many concurrent transfers (KV load/offload, prefill-to-decode), \sys schedules them within the compute overlap window at the minimum bandwidth required to complete on time, and adapts the control plane to support such transfers.
Evaluated across frontier models (GLM-5.3, DeepSeek-V4-Pro, Llama 4 Maverick) and representative workloads,
    \sys achieves up to 19.9$\times$ lower time-to-first-token (TTFT) and up to 3.13$\times$ higher prefill-heavy throughput at matched TTFT than three baselines (Mooncake, LMCache, FlexKV).
\end{abstract}

\section{Introduction}
\label{sec:intro}

Agentic workloads such as software engineering~\cite{sweagent}, scientific discovery~\cite{aiscientist}, and computer automation~\cite{osworld}
    are transforming large language model (LLM) serving from short, stateless queries into long-running, multi-turn sessions.
Across dozens to hundreds of tool calls,
    contexts routinely grow past hundreds of thousands of tokens,
    yet over 95\% of each turn's input repeats the preceding prefix.
Recomputing Transformer key-value (KV) states over these repeated tokens
    wastes expensive GPU compute and inflates both time-to-first-token (TTFT) and serving cost.
Prefix caching~\cite{sglang,vllm,promptcache},
    which retains computed KV states across turns,
    has become a primary lever for lowering LLM inference cost.

\begin{figure}[t]
    \centering
    \includegraphics[width=0.72\columnwidth]{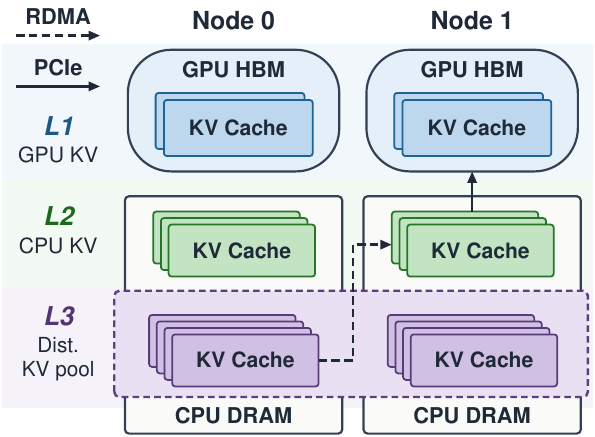}
    \caption{Three-tier KV cache hierarchy in LLM serving.}
    \label{fig:hierarchy}
\end{figure}

Realizing this cost reduction at scale requires moving beyond scarce, expensive GPU high-bandwidth memory (HBM),
    which cannot hold terabyte-scale KV footprints across concurrent sessions.
Production systems therefore pool abundant, far cheaper host DRAM across nodes into a shared remote tier (L3)
    beneath each node's local HBM (L1) and host DRAM (L2) (Figure~\ref{fig:hierarchy})~\cite{cachedattention,strata,mooncake,lmcache,flexkv}.
Yet remote L3 hits incur a 1.7--2.8$\times$ prefill slowdown (\S\ref{sec:background}),
    significantly undermining the economic value of pooled DRAM.
To avoid this latency gap,
    clusters can route requests to nodes holding their cached prefixes,
    but this builds queues on busy nodes while leaving other GPUs idle.
Conversely,
    load balancing avoids these queues,
    but triggers frequent remote L3 hits that leave GPUs waiting on remote transfers.
Either way,
    clusters waste GPU capacity and must add nodes to meet latency targets.

Closing this gap is challenging because paged, layer-wise KV loading
    fundamentally conflicts with passive, receiver-driven remote retrieval~\cite{mooncake,nixl}.
Modern engines store KV states in small, scattered PagedAttention blocks~\cite{vllm},
    using GPU-assisted I/O~\cite{strata,flexkv} to saturate local PCIe bandwidth
    while overlapping upcoming layers' transfers with earlier layers' execution.
Under a passive remote node, however,
    receivers cannot achieve both large transfers and layer-wise overlap.
Reading directly from remote DRAM into paged GPU memory~\cite{ibgda}
    turns each scattered per-layer block into a small RDMA transfer,
    overwhelming the NIC before saturating network bandwidth.
To issue large transfers instead,
    conventional KV pools~\cite{mooncake,lmcache,flexkv} first pull full multi-layer blocks into local host DRAM
    before loading them layer by layer onto the GPU.
Yet staging these full blocks in host DRAM forces the remote transfer to finish before local layer-wise loading begins,
    so the transfer cannot overlap with the request's own execution.
As a result,
    these systems can hide remote latency only by prefetching while requests wait in a queue,
    which breaks down when load balancing routes requests to lightly loaded nodes with short queues.

In this paper, we present \sys,
    a distributed KV caching framework that collapses local and remote host DRAM into a perceptually flat cache tier.
Rather than treating remote nodes as passive memory,
    \sys shifts distributed KV retrieval to an active, source-driven paradigm
    that decouples CPU memory layout, network transfer granularity, and layer-wise GPU execution.
Using underutilized source CPUs to assemble scattered per-layer blocks into contiguous chunks
    and stream them directly into destination GPU memory during prefill,
    \sys eliminates destination host staging and overlaps remote transfers with layer-wise execution without sacrificing network throughput.

Three coordinated subsystems realize this paradigm across data transfer, link scheduling, and cache management.
To saturate RDMA links without amplifying host DRAM traffic or stalling prefill,
    \emph{coalesced direct streaming} gathers scattered blocks on the source CPU through last-level-cache staging rings~\cite{ddio,amd_epyc},
    writes contiguous chunks into a compact GPU ring buffer via GPUDirect RDMA~\cite{gpudirect_rdma},
    and restores each layer directly during forward execution while unifying local and remote loads.
To arbitrate shared PCIe and NIC links across concurrent prefix loads, prefill-to-decode transfers, and background offloads,
    \emph{layer-paced I/O scheduling} derives per-batch transfer rates from predicted per-layer execution times
    and enforces priority-aware pacing at the sender.
Finally, to coordinate active transfers without stalling prefill or breaking cross-node prefixes,
    a \emph{global cache control plane} prepares transfer sessions off the critical path
    and enforces cluster-wide leaf-only eviction over a global prefix index.

We build \sys atop Mooncake~\cite{mooncake} and integrate it into SGLang~\cite{sglang} in roughly 500 lines of Python,
    evaluating it on an H200 InfiniBand cluster across three frontier models (GLM-5.3, DeepSeek-V4-Pro, and Llama 4 Maverick)
    and three real-world workloads (Agent, RAG, and Conversation).
On fragmented transfers (256~B--256~KiB),
    \sys achieves 90.7--92.5\% of contiguous RDMA bandwidth.
As a result,
    when reusing remote CPU KV cache,
    \sys achieves 95.4--99.7\% of local GPU KV cache prefill speed for extend lengths of 2K--8K tokens.
End-to-end against Mooncake~\cite{mooncake}, LMCache~\cite{lmcache}, and FlexKV~\cite{flexkv},
    \sys reduces TTFT by up to 19.9$\times$,
    increases prefill-heavy throughput by up to 3.13$\times$ at matched TTFT,
    and makes simple load-balanced routing optimal.
We further validate \sys's core data plane on an ARM64--Ascend 950DT node,
    demonstrating generality beyond x86--NVIDIA platforms.
We will open-source \sys's code and artifacts upon publication.

This paper makes the following contributions:
\squishlist
    \item A characterization and root-cause analysis of the local--remote KV cache latency gap in distributed LLM serving.
    \item \sys, an active, source-driven KV caching framework with coalesced direct streaming, layer-paced I/O scheduling, and a global cache control plane.
    \item A comprehensive evaluation demonstrating near-GPU remote KV speed and substantial end-to-end gains.
\squishend

\section{Background and Motivation}
\label{sec:background}
\begin{figure}[t]
    \centering
    \includegraphics[width=0.7\columnwidth, page=1]{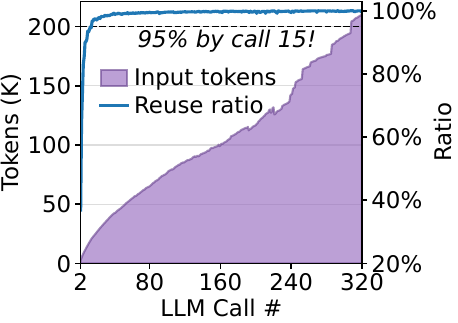}
    \caption{Context growth and prefix reuse in agentic sessions.}
    \label{fig:context}
\end{figure}
\subsection{Context Explosion in the Agentic Era}
Agentic workloads fundamentally change the request structure seen by LLM serving systems~\cite{sweagent,aiscientist,osworld}.
Instead of independent, short-lived queries,
    a single user task unfolds into a long chain of dependent LLM calls
    as the agent plans, invokes external tools, and incorporates their outputs into subsequent prompts.
Each step carries forward the accumulated session trace
    and appends a new round of model outputs or environment feedback,
    driving input lengths steadily upward.
Figure~\ref{fig:context} shows this growth in user sessions collected from coding agents
    such as Claude Code and Codex~\cite{claude_code,codex},
    where average context length surpasses 200K tokens by the 320th call.
Yet because each invocation mostly extends the previous prompt,
    consecutive requests share nearly identical prefixes.
By the 15th call,
    over 95\% of input tokens belong to a prefix carried over from the preceding step.

Exploiting this overlap is critical for lowering serving latency and compute cost.
LLM inference comprises a parallel \emph{prefill} phase that computes per-layer key and value (KV) states over the prompt,
    followed by autoregressive \emph{decode} that attends to those states~\cite{orca,zhong2024distserve}.
Without reuse, each agentic step recomputes KV states over hundreds of thousands of repeated tokens.
Serving engines therefore employ \emph{prefix caching}~\cite{sglang,vllm,promptcache}
    to persist KV states across requests so prefill processes only the uncached suffix.

\subsection{KV Cache Hierarchy at Scale}
Retaining reusable KV states across many long-running sessions quickly outstrips GPU memory,
    leading modern serving systems to organize the KV cache into a three-tier hierarchy~\cite{cachedattention,mooncake,lmcache,strata} (Figure~\ref{fig:hierarchy}).
Within each node, two local tiers hold active and recently evicted prefixes.
GPU HBM acts as the first tier (L1),
    holding active KV states that attention kernels read directly during inference,
    yet model weights claim most of this capacity and leave limited headroom for cached prefixes.
Even with a memory-efficient hybrid attention design,
    Qwen3.5-397B~\cite{qwen35} consumes 794~GB for its weights and 31~KB of BF16 KV cache per token,
    or 31~GB for a single 1M-token context.
Serving engines therefore spill cold entries over PCIe into each node's larger host DRAM as a second local tier (L2)~\cite{cachedattention,infinigen,strata},
    reloading them on demand when later requests match.

At cluster scale, production deployments extend this hierarchy one tier further across nodes.
Because serving clusters run multiple model replicas
    and often disaggregate prefill and decode onto separate nodes~\cite{zhong2024distserve,mooncake},
    node-local L2 caches alone cannot share prefixes across replicas
    or tap idle host memory on peer and decode nodes.
Serving systems therefore unify host DRAM across nodes through \emph{KV pooling}~\cite{mooncake,lmcache,flexkv},
    exposing remote host memory as a shared third tier (L3) beneath each instance's local L2.
When a prefill instance misses in L1 and L2,
    it fetches matching prefixes from L3 over RDMA into local host DRAM before loading them onto the GPU (Figure~\ref{fig:hierarchy}),
    boosting prefix hit rates without tying requests to cache-holding nodes.

\begin{figure}[t]
    \centering
    \begin{minipage}[t]{0.485\columnwidth}
        \centering
        \includegraphics[width=\linewidth, page=1]{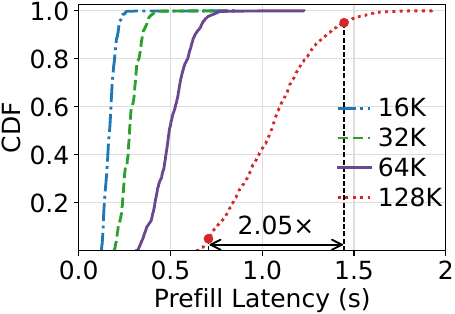}
        \caption{Prefill latency at $\sim$95\% hit rate.}
        \label{fig:motivation}
    \end{minipage}
    \hfill
    \begin{minipage}[t]{0.485\columnwidth}
        \centering
        \includegraphics[width=\linewidth, page=1]{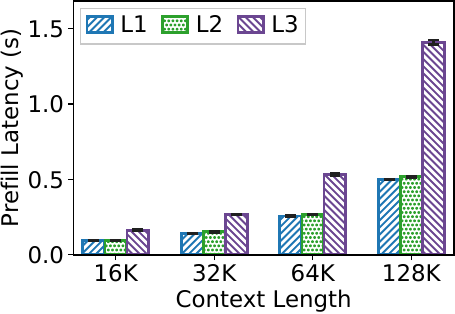}
        \caption{Prefill latency across isolated tiers.}
        \label{fig:hier_perf}
    \end{minipage}
\end{figure}
\subsection{The Cost of a Cache Hit}
Although three-tier caching increases prefix reuse,
    a high hit rate does not guarantee consistently fast prefill.
We observe this gap in a production deployment serving GLM-5.3 on SGLang with Mooncake across H200 nodes on 400~Gb/s InfiniBand.
Figure~\ref{fig:motivation} plots prefill latency (KV loading plus forward execution, excluding queuing)
    for sampled batches grouped by context length at roughly 95\% cache hit rate.
Even at matched context lengths and hit rates,
    prefill latency varies widely and the spread widens with context length,
    reaching a 2.05$\times$ P95-to-P5 ratio at 128K tokens.
This variance suggests that prefill speed depends on which tier serves each hit.

To isolate per-tier cost on the same setup,
    we construct matched-hit-rate batches whose reusable KV states reside entirely in GPU HBM (L1),
    local host DRAM (L2), or remote host DRAM (L3) (Figure~\ref{fig:hier_perf}).
Local L2 hits add modest overhead even though the engine must copy KV states into GPU HBM,
    increasing mean prefill latency by only 1.9--8.8\% over L1 hits.
Remote L3 hits, however, impose a steep penalty,
    reaching 1.7--2.8$\times$ L1 latency and 1.7--2.7$\times$ L2 latency.
At 128K tokens, prefill takes 500.2~ms on L1 and 516.7~ms on L2,
    but jumps to 1,408.5~ms on L3.
This sharp gap between local tiers and remote L3 shows that
    the bottleneck is not keeping KV states in DRAM,
    but fetching them across nodes.

\subsection{Barriers to Efficient Remote KV Access}
\label{sec:inefficiencies}
To understand this gap, we examine how serving engines load KV states along each tier's path.
Modern inference engines use PagedAttention~\cite{vllm},
    which partitions KV states into fixed-size KV blocks (pages) of 16--64 tokens
    to eliminate allocation waste and enable fine-grained prefix sharing across requests.
Because these blocks are scattered across memory,
    restoring a cached prefix requires moving many small, non-contiguous regions.
Meanwhile, the forward pass executes sequentially across layers,
    and each layer depends only on its own KV states.
Serving engines therefore use \emph{layer-wise loading} to overlap data movement with computation within a request,
    fetching upcoming layers' KV states while earlier layers execute so each layer arrives before its computation begins.
Loading by layer further fragments transfers,
    since each fetch moves a single layer's slice rather than an entire KV block.
An efficient loading path must sustain high bandwidth on fragmented transfers
    while meeting per-layer deadlines.

For local L2 hits, prior systems meet both requirements via GPU-assisted I/O~\cite{strata,flexkv}.
Rather than issuing individual copy operations for each fragmented block,
    GPU kernels read local host DRAM directly,
    using massive thread concurrency to hide small-transfer overhead
    and saturate the host--GPU interconnect.
Combined with layer-wise pipelining,
    this direct path hides most loading latency behind computation,
    explaining the modest overhead of L2 hits.

Extending this GPU-assisted path to remote L3 memory, however, breaks down.
Although GPU-initiated communication such as InfiniBand GPUDirect Async (IBGDA)~\cite{ibgda,deepep,ucclep} lets GPU kernels
    issue RDMA READs directly to remote host DRAM,
    remote access behaves fundamentally differently from local memory access.
Whereas local loads rely on massive thread concurrency to amortize small reads
    over the host--GPU interconnect,
    GPU-initiated remote loads turn each scattered fragment into a separate RDMA operation
    that consumes finite NIC resources.
Even when remote tiers store coarser chunks (256--512 tokens),
    direct RDMA READs into the GPU's paged KV pool remain bounded by the GPU's per-layer page size
    (typically 1--64 tokens).
Each fragment therefore spans only hundreds of bytes to tens of KB,
    turning a 128K-token prefix load into over 100K scattered RDMA operations.
Saturating a 400~Gb/s NIC at KB-scale granularity requires millions to tens of millions of operations per second,
    so NIC message rates, work-queue capacity, and the per-queue-pair (QP) cap on outstanding RDMA READs (typically 16)
    become bottlenecks long before network bandwidth saturates~\cite{nvshmem_device_apis,ibv_query_device}.
Massive GPU parallelism can therefore no longer compensate for small transfer sizes.

Unable to rely on direct GPU-initiated reads,
    existing systems~\cite{mooncake,lmcache,flexkv} instead fall back to a two-stage path.
They first fetch all matching KV blocks across all layers from remote nodes into local host DRAM via one-sided RDMA READs,
    and only then feed them through the local, layer-wise GPU loading path.
Beyond adding extra host memory traffic and staging buffer overhead,
    this two-stage design prevents the remote fetch from overlapping with the request's own forward pass.
Because the remote fetch must finish before layer-wise loading begins,
    only the second stage overlaps with layer execution.
To hide the first stage, these systems rely on inter-request prefetching~\cite{cachedattention,mooncake},
    fetching remote KV states for queued requests while the GPU serves earlier ones.
This strategy requires enough queuing time to absorb the remote transfer,
    yet clusters use L3 pooling in part to route requests to lightly loaded nodes where queues are short.
Without an adequate prefetch window,
    remote transfers fall directly onto the inference critical path,
    stalling the GPU.

\subsection{Insights and Opportunities}
The gap between remote and local hits is not inherent to hardware or LLM execution.
Modern RDMA links match per-GPU local PCIe bandwidth,
    GPUDirect RDMA~\cite{gpudirect_rdma} lets NICs write directly into GPU HBM,
    and prefill consumes layers sequentially regardless of where a prefix resides,
    needing each layer only as its computation begins.

Instead, the gap stems from treating source nodes as passive memory under receiver-driven pulls.
Direct remote reads stall on NIC operation limits under per-layer fragmentation,
    while two-stage host pulls forfeit intra-request layer-wise overlap.
Streaming fragmented per-layer KV blocks directly into GPU HBM at near line rate
    requires active source participation,
    which in turn reshapes transfer scheduling and cluster-wide cache management.
This shift enables serving engines to access cluster-wide host DRAM as one unified tier at local-memory speed.
\section{Design}
\label{sec:design}
\subsection{Overview}
\begin{figure}[t]
    \centering
    \includegraphics[width=0.81\columnwidth]{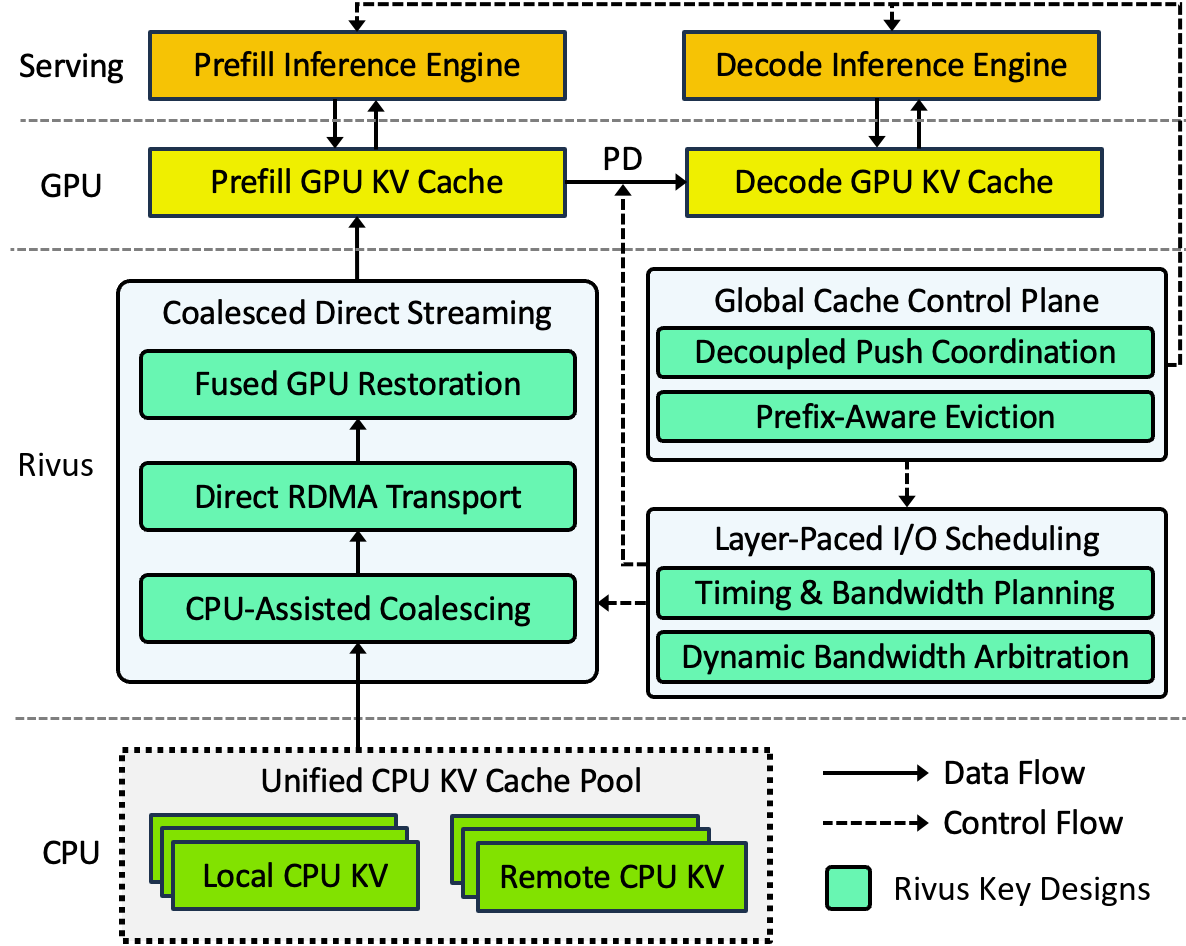} 
    \caption{Architectural overview of \sys.}
    \label{fig:overview} 
\end{figure}

\sys turns distributed CPU memory across an inference cluster into a unified KV cache tier
    accessible nearly as fast as GPU memory.
As shown in Figure~\ref{fig:overview},
    \sys sits between LLM serving engines and the cluster-wide CPU KV cache pool spanning local and remote host memory.
Serving engines retain request scheduling and GPU KV allocation
    while delegating cross-tier KV movement and distributed CPU cache management to \sys
    across both disaggregated and colocated deployments.

Across a request's lifecycle,
    \sys coordinates three subsystems (Figure~\ref{fig:overview}).
While a request awaits scheduling,
    the engine queries the \emph{global cache control plane} (\S\ref{sec:management})
    to locate matched prefixes in the unified pool and prepare source-side transfer sessions off the critical path.
Once the request is dispatched for prefill,
    \emph{coalesced direct streaming} (\S\ref{sec:streaming}) feeds cached KV states layer by layer
    from local or remote host DRAM directly into the prefill GPU in overlap with forward computation.
In parallel,
    \emph{layer-paced I/O scheduling} (\S\ref{sec:scheduling}) assigns per-transfer bandwidth budgets
    that meet layer execution deadlines while arbitrating shared PCIe and network links across concurrent prefix loads,
    prefill-to-decode (PD) transfers, and background offloads.
In disaggregated deployments,
    completed layers' KV states missing from the decode GPU stream layer by layer to the decode node under the same scheduler.
After prefill finishes,
    \sys offloads newly computed KV states asynchronously into the unified CPU pool,
    where the global cache control plane manages placement and prefix-aware eviction.

\subsection{Coalesced Direct Streaming}
\label{sec:streaming}
To eliminate destination host staging (\S\ref{sec:inefficiencies}),
    \sys must reconcile three conflicting constraints across CPU storage, the network, and GPU execution.
CPU caches store KV states in scattered pages for fine-grained prefix sharing,
    RDMA NICs require large contiguous transfers to saturate network bandwidth,
    and GPUs consume KV states layer by layer under tight HBM and compute budgets.
\sys resolves this tension through \emph{coalesced direct streaming},
    an asynchronous CPU--NIC--GPU pipeline
    that decouples storage layout, transfer granularity, and layer-wise GPU consumption.
Source CPUs gather scattered per-layer slices into contiguous chunks,
    NICs write ready chunks directly into a compact destination GPU ring buffer via GPUDirect RDMA,
    and the destination GPU scatters each layer's KV states into paged GPU memory inline during the forward pass.

\begin{figure}[t]
\centering
\begin{lstlisting}[style=rivelapi]
// Prepare per-layer gather descriptors at src (L layers)
StreamSession OpenStream(src_pages, L);
// Async RPC at launch: bind dst ring & RDMA-push L layers
void StreamKVLayers(sess, dst_ring, slot_off, bw_limit);
// Fused in layer-l KV-write kernel: sync, scatter, free
__device__ void RestoreKVLayer(dst_ring, l, dst_pages);
// Release staging descriptors and unpin session
void CloseStream(sess);
\end{lstlisting}
\caption{Coalesced direct streaming primitives.}
\label{fig:primitives}
\end{figure}
\para{Stream abstraction and primitives.}
Coalesced direct streaming connects a serving engine that executes layer by layer
    with a pipeline that moves data asynchronously across source CPUs, NICs, and destination GPUs.
To bridge them without forcing the engine to manage cross-node state or issue RPCs at every layer,
    \sys introduces a stateful \emph{stream} (\texttt{StreamSession}) abstraction.
Each stream represents one source node's ordered KV transfer for a request from layer~$0$ to layer~$L-1$,
    prepared and triggered once so the source pushes layers continuously into the GPU ring buffer (\texttt{dst\_ring}) ahead of consumption.
Figure~\ref{fig:primitives} summarizes its four primitives.
Before execution,
    the runtime calls \texttt{OpenStream} on each source node to resolve matched CPU pages (\texttt{src\_pages}) across all $L$ layers into gather descriptors.
When prefill starts,
    the runtime calls \texttt{StreamKVLayers} once per stream via an asynchronous RPC
    to push all $L$ layers into the stream's assigned slice (\texttt{slot\_off}) of \texttt{dst\_ring} under rate limit \texttt{bw\_limit} (\S\ref{sec:scheduling}).
At each layer \texttt{l},
    the serving engine calls \texttt{RestoreKVLayer} inline on the GPU to scatter arrived chunks from \texttt{dst\_ring} into \texttt{dst\_pages},
    and the runtime calls \texttt{CloseStream} after prefill to free session resources.

\para{Source CPU coalescing.}
To feed multiple high-speed NICs at rates such as 200\,GB/s per socket,
    each source node must convert scattered, page-major KV blocks into contiguous, layer-major chunks without exhausting host DRAM bandwidth.
Because GPU-intensive prefill leaves host CPUs largely underutilized,
    \sys runs parallel gather workers pinned to the NUMA domains storing the source KV pages.
However, staging assembled chunks in host DRAM triples memory traffic.
Transferring a KV volume $V$ incurs $1V$ for CPU reads from source pages,
    $1V$ for CPU writes into the staging buffer,
    and $1V$ for NIC DMA reads over PCIe,
    exhausting host DRAM bandwidth before saturating the NICs.

\begin{figure}[t]
    \centering
    \includegraphics[width=0.89\columnwidth]{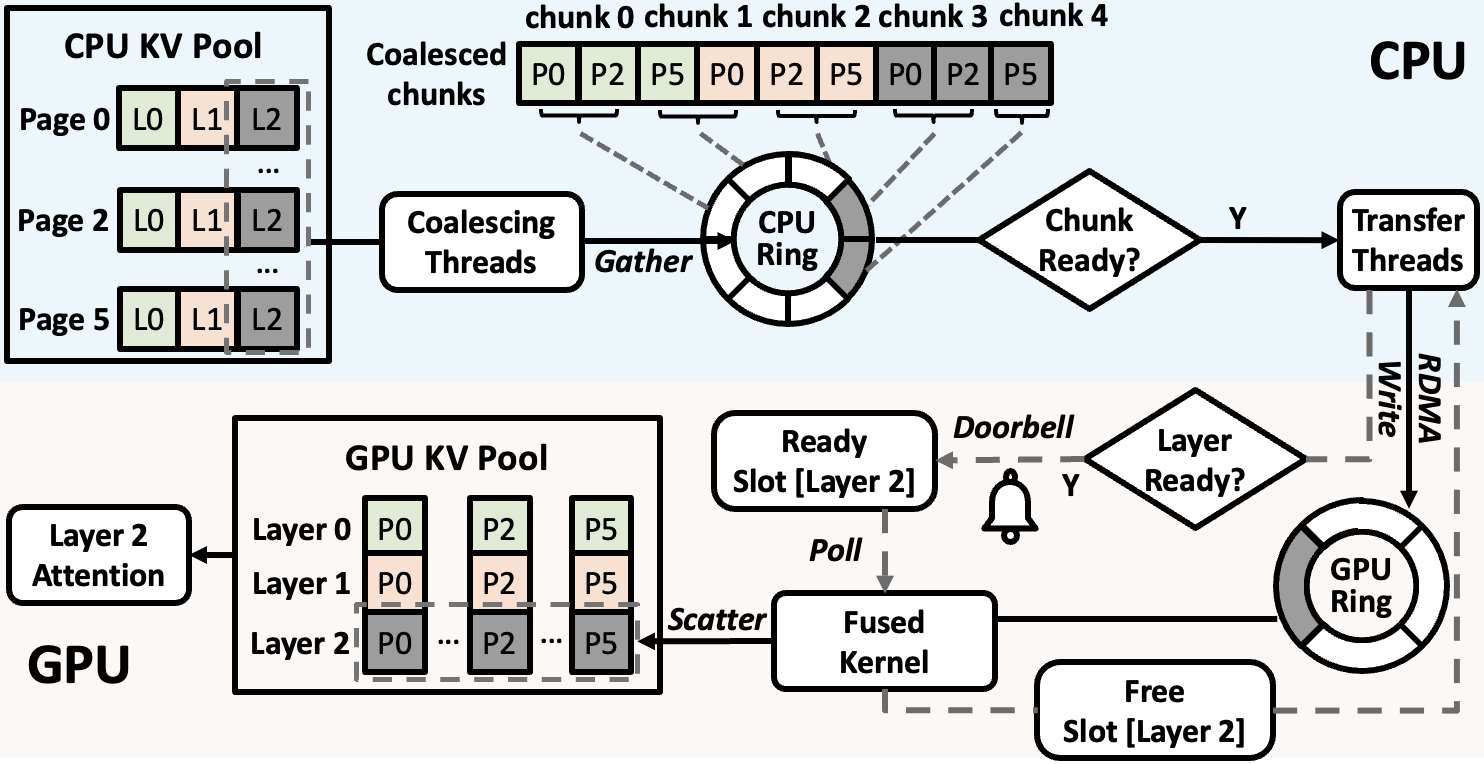} 
    \caption{Coalesced direct streaming workflow. Source CPUs coalesce fragmented blocks into contiguous chunks pushed via RDMA to the GPU ring, restoring Layer~2 upon its doorbell.}
    \label{fig:streaming} 
\end{figure}

To prevent this memory amplification,
    \sys pipelines chunk assembly with NIC transmission through one compact producer--consumer staging ring per NIC rail,
    as shown in the upper part of Figure~\ref{fig:streaming}.
\sys bounds each NUMA domain's pipelined working set within CPU last-level cache (LLC) capacity
    and recycles slots immediately upon RDMA completion so in-flight chunks remain LLC-resident.
Through cache-coherent I/O such as Intel Data Direct I/O (DDIO)~\cite{ddio} and AMD Data Fabric coherent DMA~\cite{amd_epyc},
    NIC DMA reads are then served directly from the LLC rather than DRAM,
    cutting DRAM traffic to the unavoidable $1V$ source read (\S\ref{sec:ascend}).

\para{Direct RDMA transport.}
Once chunks are assembled in the staging ring,
    \sys delivers them to the destination GPU through a single NIC-driven GPUDirect RDMA write path that unifies local and remote transfers.
Even when the source CPU and destination GPU reside on the same node,
    the local NIC is used to write the chunks into GPU HBM via RDMA loopback.
Because the NIC drives the transfer directly,
    \sys keeps local transfers SM-free and bypasses the CUDA runtime,
    avoiding the interference of frequent \texttt{cudaMemcpyAsync} calls or GPU-initiated PCIe reads.

Since one-sided RDMA WRITEs deposit chunks asynchronously into \texttt{dst\_ring} without notifying the receiver,
    senders and the destination GPU must explicitly synchronize layer arrival and slot reuse.
To avoid races across multiple source nodes without cross-node locks or RDMA atomics,
    each source writes into its own disjoint slice (\texttt{slot\_off}) of \texttt{dst\_ring}
    and uses dedicated readiness and slot-free flags on the destination GPU.
As parallel queue pairs (QPs) within a source can reorder writes,
    workers wait until local completion queue entries (CQEs) confirm that all chunk RDMA WRITEs for a layer have finished
    before sending an RDMA WRITE doorbell to set that source's readiness flag,
    as shown in the lower part of Figure~\ref{fig:streaming}.
After the GPU consumes a layer and marks the slot free,
    each source checks its slot-free flag via an RDMA READ before reusing the slot.

\para{Destination GPU restoration.}
At the destination GPU,
    incoming chunks must be buffered ahead of execution and scattered into non-contiguous KV pages.
Pre-allocating receive buffers for all $L$ layers would consume gigabytes of HBM,
    while running separate or persistent I/O kernels would add launch overhead and compete with prefill for SMs.
\sys instead receives incoming RDMA writes in a compact GPU ring buffer (\texttt{dst\_ring}) of only $K$ layer slots ($K = 3$ or $4$),
    providing enough pipeline depth for upcoming layers to arrive ahead of execution.
To scatter chunks into paged KV memory without extra kernel launches,
    \sys fuses \texttt{RestoreKVLayer} into the existing kernel that stores newly computed KV states after query--key--value (QKV) projection~\cite{vllm,sglang,flashinfer}.
Inside this kernel,
    the GPU polls participating sources' readiness flags with acquire semantics,
    scatters arrived chunks from \texttt{dst\_ring} into \texttt{dst\_pages} via local HBM copies as illustrated for Layer~2 in Figure~\ref{fig:streaming},
    and marks each slot free with release semantics.
Combined with NIC-driven writes into the compact ring,
    this fused restoration incurs minimal compute and memory overhead compared with GPU-assisted host-to-device transfers~\cite{strata,flexkv}.

\begin{figure}[t]
    \centering
    \includegraphics[width=0.88\columnwidth]{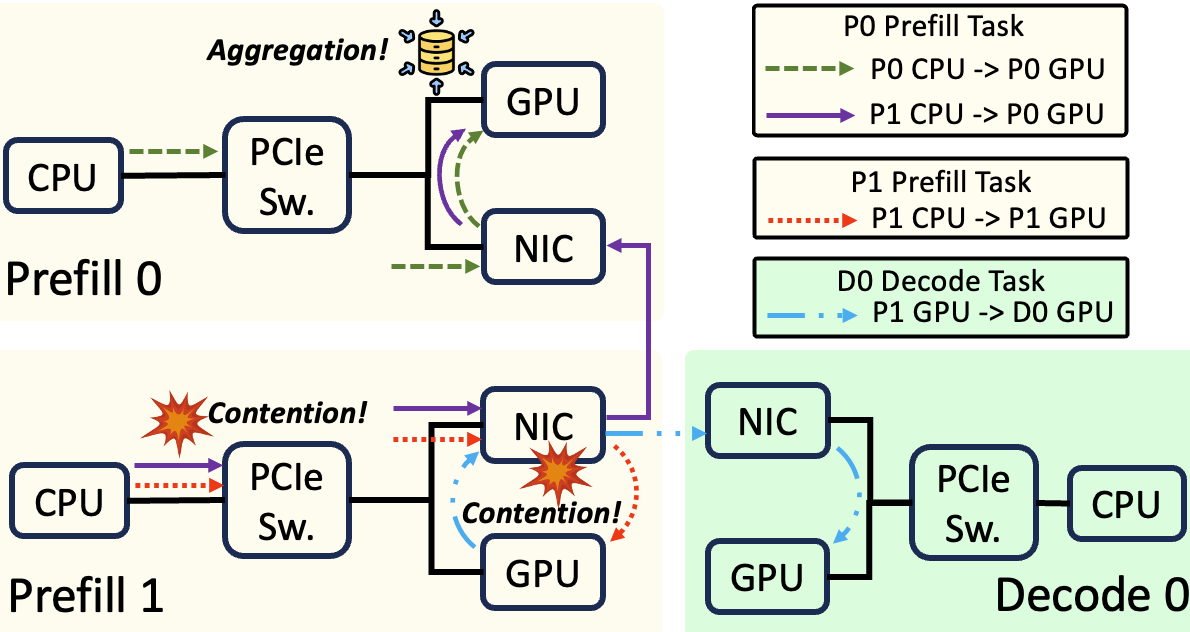}
    \caption{I/O contention across three concurrent transfers. Outbound flows collide on Prefill~1's egress, while incoming flows converge on Prefill~0's batch.}
    \label{fig:contention}
\end{figure}

\subsection{Layer-Paced I/O Scheduling}
\label{sec:scheduling}
While coalesced direct streaming makes individual KV loads fast,
    distributed serving runs many transfers concurrently across shared interconnects.
In practice,
    prefix KV loads coexist with prefill-to-decode (PD) transfers and background KV offloads,
    competing for the same PCIe links and NICs.
Maximizing every transfer's throughput blindly creates severe I/O hotspots and stalls latency-critical inference.

The key insight behind \sys's I/O scheduling is that
    concurrent transfers do not need full link bandwidth to avoid stalling inference.
Each transfer type has distinct urgency,
    and even latency-sensitive transfers only need each layer's KV blocks to arrive before their computation deadline.
\sys therefore computes each transfer's minimum required bandwidth from predicted layer execution times
    and enforces these limits through \texttt{StreamKVLayers}'s \texttt{bw\_limit} parameter.
Below,
    we characterize I/O contention across senders and receivers,
    derive our layer-specific timing model and bandwidth-planning algorithm,
    and describe how \sys arbitrates shared links dynamically.

\para{Contention analysis and asymmetric scheduling.}
To determine where bandwidth should be planned and enforced,
    we trace three concurrent transfers in Figure~\ref{fig:contention},
    comprising Prefill~0's KV load (from its local CPU and Prefill~1's remote CPU),
    Prefill~1's local KV load,
    and a PD transfer from Prefill~1's GPU to Decode~0's GPU.
On the sender side,
    independent flows serving different destinations collide on shared outbound links.
Prefill~1 sources all three transfers,
    creating two outbound bottlenecks.
Its local KV load and Prefill~0's remote load exit Prefill~1's CPU together and contend on CPU-side PCIe egress,
    while all three flows contend on Prefill~1's NIC because local loads traverse the NIC via RDMA loopback (\S\ref{sec:streaming}).
Background KV offloads can likewise contend on a sender's GPU-side PCIe and NIC bandwidth.
Because no single receiver observes all outbound flows from a sender,
    outbound links require sender-side arbitration.

On the prefill receiver side,
    incoming flows serve a single active batch rather than competing tasks,
    removing the need for receiver-side arbitration.
On Prefill~0,
    local and remote loads share NIC-to-GPU PCIe ingress under one aggregate bandwidth budget paced to that batch's layer execution.
Moreover,
    KV loads and PD transfers never collide on GPU ingress,
    because disaggregated serving separates prefill and decode onto different nodes while colocated serving has no PD transfers.
Knowing the batch schedule and per-source prefix distribution,
    the prefill receiver is instead the natural place to plan each batch's bandwidth demand.

This sender--receiver asymmetry decouples bandwidth planning from enforcement.
For KV loads,
    the prefill receiver computes the batch's aggregate budget,
    splits it across source nodes proportionally to their matched KV blocks,
    and sends each source's \texttt{bw\_limit} via \texttt{StreamKVLayers}.
For PD transfers,
    the prefill sender executes the batch and computes the required rate locally.
Given explicit rate targets for every outgoing transfer,
    each sender arbitrates its shared outbound links across destinations.

\para{Layer-specific timing estimation.}
Computing tight bandwidth budgets requires predicting how long each layer executes.
Estimating only total prefill latency is insufficient because both execution time and KV volume vary substantially across layers.
This variation is especially pronounced in models that employ sparse or hybrid attention mechanisms (such as DSA~\cite{deepseek_v32} and CSA/HCA~\cite{deepseek_v4}),
    where we observe up to a $10\times$ execution-time gap between the fastest and slowest layers within a single batch.

\begin{algorithm}[t]
\SetAlCapFnt{\small}
\SetAlCapNameFnt{\small\bfseries}
\newcommand{\BandwidthCaptionLayout}[1]{{\raggedright #1\par}}
\SetAlgoCaptionLayout{BandwidthCaptionLayout}
\caption{Layer-Paced Bandwidth Planning}
\label{alg:bandwidth}
\footnotesize
\DontPrintSemicolon
\SetAlgoNoEnd
\SetAlgoLined
\SetNlSty{textnormal}{}{}
\SetAlgoNlRelativeSize{-1}
\SetInd{0.5em}{1em}
\SetKwInput{BandwidthInput}{Input}
\SetKwInput{BandwidthOutput}{Output}

\BandwidthInput{predicted layer times $\{\widehat{t}_\ell\}_{\ell=0}^{L-1}$, layer KV sizes $\{b_\ell\}_{\ell=0}^{L-1}$,
    transfer type $\mathit{type}\in\{\mathrm{load},\mathrm{PD}\}$, tolerance $\Delta > 0$, margin $\eta$.}
\BandwidthOutput{scaled bandwidth demand $\eta \cdot \mathit{required\_bw}$.}
\BlankLine
$\mathit{order} \gets [0, \ldots, L-1]$ \textbf{if} $\mathit{type} = \mathrm{load}$ \textbf{else} $[L-1, \ldots, 0]$\;
$\mathit{cumulative\_bytes} \gets 0,\; \mathit{cumulative\_window} \gets 0,\; \mathit{required\_bw} \gets 0$\;
\For{$\ell \in \mathit{order}$}{
    $\mathit{cumulative\_bytes} \gets \mathit{cumulative\_bytes} + b_\ell$\;
    $\mathit{current\_bw} \gets \mathit{cumulative\_bytes} / (\mathit{cumulative\_window} + \Delta)$\;
    $\mathit{required\_bw} \gets \max(\mathit{required\_bw}, \mathit{current\_bw})$\;
    $\mathit{cumulative\_window} \gets \mathit{cumulative\_window} + \widehat{t}_\ell$\;
}
\Return $\eta \cdot \mathit{required\_bw}$\;
\end{algorithm}

Accordingly,
    \sys fits a separate regression model for each layer $\ell$,
    capturing cross-layer heterogeneity.
For a batch of $B$ requests,
    let $p_i$ and $q_i$ denote the cached prefix length and newly extended token count of request $i$.
\sys estimates the execution time of layer $\ell$ as:
\begin{equation*}
    \widehat{t}_{\ell}
    = \alpha_{\ell}
    + \beta_{\ell} Q
    + \gamma_{\ell} H
    + \delta_{\ell} Q^{2},
\end{equation*}
where $Q = \sum_{i=1}^{B} q_i$ and $H = \sum_{i=1}^{B} p_i q_i$.
The four terms capture fixed kernel overhead,
    linear token projections and feed-forward work,
    attention over cached prefixes,
    and batch-level nonlinear execution effects from the total extended token count $Q$.
At startup,
    \sys profiles synthetic batches across varying batch sizes, prefix lengths, and extension lengths,
    and fits each layer's four scalar coefficients via least-squares regression.
Because each layer stores only four coefficients and evaluates a closed-form expression on the CPU,
    per-layer modeling incurs negligible memory and runtime overhead
    while achieving high accuracy (\S\ref{sec:analysis}).

\para{Layer-paced bandwidth planning.}
Given the predicted layer times $\{\widehat{t}_\ell\}$ and per-layer transfer volumes $\{b_\ell\}$,
    \sys computes a single constant bandwidth across all $L$ layers
    that meets every layer's deadline without stalling inference (Algorithm~\ref{alg:bandwidth}),
    avoiding per-layer rate updates.
Here, $b_\ell$ denotes matched prefix KV bytes for prefix loads
    or prefilled KV bytes missing from the decode GPU for PD transfers,
    while offloads have no deadline and use spare capacity.

Algorithm~\ref{alg:bandwidth} first selects a traversal order from each layer's readiness and deadline (Line~1).
For prefix loads,
    cached blocks are ready at batch start and due before layer $\ell$ executes,
    so the sweep runs forward ($0 \to L-1$) to check layers $0$ through $\ell$ against the preceding compute window.
For PD transfers,
    layer $\ell$'s KV blocks become ready only after layer $\ell$ finishes and are due by prefill completion,
    so the sweep runs backward ($L-1 \to 0$) to check suffix deadlines for layers $\ell$ through $L-1$ against the remaining compute window,
    while transmission still proceeds forward during prefill.

The loop then sweeps all layers to find the tightest cumulative bandwidth bottleneck (Lines~2--7).
Because streaming is continuous,
    slack in slower layers absorbs bursts in neighboring layers
    by buffering upcoming load layers in \texttt{dst\_ring} or draining earlier PD layers.
Each step adds $b_\ell$ to the cumulative bytes,
    divides by the accumulated compute window plus latency tolerance $\Delta > 0$,
    and updates $\mathit{required\_bw}$ with the maximum ratio across layers.
Line~7 adds $\widehat{t}_\ell$ only after evaluating layer $\ell$,
    since layer~$\ell$'s load must finish before layer $\ell$ starts whereas its PD transfer starts only after layer $\ell$ completes.
Consequently, $\Delta > 0$ also bounds the zero-window boundary rate at layer~$0$ (loads) and layer~$L-1$ (PD).

Finally,
    Line~8 scales $\mathit{required\_bw}$ by a safety factor $\eta$ ($\Delta = 10$~ms, $\eta = 1.3$ in practice)
    to absorb prediction error and micro-bursts.
Although \texttt{dst\_ring}'s $K$-slot capacity limits lookahead buffering under backpressure,
    sparse and hybrid models interleave slow and fast layers closely enough that $K = 3$--$4$ slots and $\eta = 1.3$
    absorb local bursts while keeping planning $O(L)$.
Models with long runs of fast layers can instead check the same $\{\widehat{t}_\ell\}$ over $K$-bounded sliding sub-windows.
In our workloads,
    aggregate load demand fits within receiver PCIe ingress
    because layer compute typically exceeds its KV streaming time.
Otherwise, recomputation would outperform remote reuse.

\para{Dynamic bandwidth arbitration.}
Even when KV load demand fits within receiver ingress capacity,
    concurrent outgoing transfers to different nodes can oversubscribe shared sender links.
To resolve this contention,
    each sender dynamically allocates outbound link bandwidth whenever transfers start or finish.
Latency-sensitive KV loads and PD transfers receive strict priority up to their planned demands,
    while background offloads utilize only remaining link capacity.
If latency-sensitive demand alone exceeds link capacity,
    \sys suspends offloads on that link and scales latency-sensitive allocations proportionally within link capacity.
This lightweight policy suffices because such oversubscription occurs only during brief traffic bursts (\S\ref{sec:analysis}).

Each sender enforces these allocations at chunk granularity using a two-level token-bucket rate limiter.
At the link level,
    a sender maintains a shared bucket for each egress resource,
    namely per-uplink CPU-side PCIe egress, per-GPU PCIe egress, and per-rail NIC bandwidth,
    replenished at its hardware capacity.
At the transfer level,
    each active transfer maintains a private bucket replenished at its allocated bandwidth.
Before issuing a chunk,
    a transfer must therefore acquire byte credits from its private bucket and every shared bucket along its path.
Specifically,
    both local (via RDMA loopback) and remote KV loads draw from CPU-side PCIe egress and NIC bandwidth,
    local offloads draw from GPU-side PCIe egress,
    and PD transfers and remote offloads draw from GPU-side PCIe egress and NIC bandwidth.

\subsection{Global Cache Control Plane}
\label{sec:management}
Coalesced direct streaming (\S\ref{sec:streaming}) and sender-side I/O scheduling (\S\ref{sec:scheduling}) create two control-plane conflicts for conventional KV cache pools.
Source-side coalescing and rate limiting require active source participation instead of one-sided RDMA READs,
    while bypassing destination host staging leaves a prefix's cached KV blocks split across nodes,
    where local eviction can invalidate cached suffix blocks on other nodes.
To resolve both conflicts without stalling prefill,
    \sys builds its global cache control plane on decoupled push coordination and cross-node prefix-aware eviction.

\para{Decoupled push coordination.}
Conventional KV-pooling systems~\cite{mooncake,lmcache,flexkv} follow a receiver-driven pull model,
    where a requesting node queries cache metadata and fetches remote KV blocks into local CPU memory via one-sided RDMA READs without involving the source CPU.
This pull model is incompatible with \sys,
    because both source-side coalescing (\S\ref{sec:streaming}) and sender-side bandwidth arbitration (\S\ref{sec:scheduling}) require active participation from each source node's CPU runtime.
However, moving naively to source-driven push places metadata lookups and session-setup RPCs directly on the prefill critical path.

To remove control overhead from the critical path,
    \sys splits each load into an off-critical-path preparation phase and a lightweight execution trigger.
During preparation, while a request waits in the scheduling queue,
    the requesting node queries a centralized metadata master that maintains a cluster-wide global prefix index (\S\ref{sec:impl}).
The master matches the longest cached prefix,
    pins the matched KV blocks against concurrent eviction,
    and returns their block locations and source node IDs.
Using these locations,
    the requester invokes \texttt{OpenStream} directly on each source node to prepare per-layer gather descriptors before execution begins.
Once the request is scheduled into a batch and assigned its GPU ring slices,
    the execution phase issues only a single asynchronous \texttt{StreamKVLayers} RPC per source
    to bind \texttt{dst\_ring} and \texttt{slot\_off} and start layer-wise streaming.
Upon completion, cancellation, or timeout,
    the requester invokes \texttt{CloseStream} on each source to release session state
    and notifies the master to unpin the matched blocks.

\para{Cross-node prefix-aware eviction.}
Bypassing destination host staging introduces a distributed eviction hazard that node-local policies cannot detect.
Suppose node~A caches prefix KV blocks $x$-$y$ in CPU memory,
    and node~B serves a request with prompt $x$-$y$-$z$.
Under the conventional two-stage path (\S\ref{sec:inefficiencies}),
    node~B first copies $x$-$y$ into its own CPU memory and later offloads the newly computed suffix $z$ there,
    leaving node~B with a complete local copy of $x$-$y$-$z$ so node~A can evict $x$-$y$ without invalidating $z$.

Under \sys's coalesced direct streaming, however,
    node~A streams $x$-$y$ directly into node~B's GPU, bypassing node~B's CPU.
When node~B then offloads $z$ to its local CPU,
    the logical prefix chain $x$-$y$-$z$ is split across nodes~A and~B.
From node~A's local view, $y$ appears as a leaf with no children although descendant $z$ resides on node~B.
Evicting $y$ therefore orphans $z$ and prevents prefix reuse.

To preserve prefix integrity across the unified CPU pool,
    \sys tracks all cached blocks in the master's global prefix index
    and enforces a global leaf-only eviction invariant.
A block is evictable only if it has no cached descendants cluster-wide
    and is not pinned by an active \texttt{StreamSession}.
This global index also guides offload placement,
    allocating free local CPU memory first,
    spilling to unused remote memory before evicting any cached prefix,
    and evicting only once cluster-wide free space is exhausted.
When eviction is needed,
    \sys chooses LRU victims among globally eligible leaf blocks,
    preferring local victims to keep offloads local.
\section{Implementation}
\label{sec:impl}
We implement \sys atop Mooncake~\cite{mooncake} in roughly 10K lines of code,
    comprising 4.5K lines of Python for engine interfaces, timing estimation, and orchestration
    and 5.5K lines of C++ for the control plane and data-plane runtime.
Building on Mooncake reuses its RDMA transport, RPC stack, multi-NIC support, and serving-engine ecosystem.

\para{Serving-engine integration.}
We integrate \sys into SGLang~\cite{sglang} via its external cache linker in about 500 lines of Python.
At startup, the linker exports GPU KV pool addresses, strides, and layer mappings across attention types.
During serving, background workers issue lookup, offload, and transfer RPCs to \sys,
    while forward-pass hooks trigger layer synchronization and manage sessions.

\para{Control plane infrastructure.}
We extend Mooncake's RPC stack on both the centralized metadata master and client nodes (\S\ref{sec:management}).
The master exposes six metadata RPCs for prefix matching, offload allocation, and pin management
    to maintain the global prefix index and enforce leaf-only eviction.
Client nodes expose \texttt{OpenStream}, \texttt{StreamKVLayers}, and \texttt{CloseStream} RPCs
    that dispatch to a per-node \texttt{PushService}
    coordinating CPU gathering, rate limiting, and RDMA writes over Mooncake's \texttt{TransferEngine}.

\para{Data plane runtime.}
Each \texttt{PushService} runs persistent per-rail CPU gather and RDMA submission threads.
An offline profiler tunes gather thread counts and staging ring sizes for the host hardware
    and saves them in a YAML profile,
    which \sys validates against the CPU, GPU, NUMA, LLC, and NIC topology at startup.

\para{AI-assisted development.}
We used OpenAI Codex to assist with implementation, refactoring, and debugging.
The authors reviewed, revised, and validated all AI-generated code before integrating it into \sys.

\section{Evaluation}
\label{sec:evaluation}

\subsection{Setup}
\para{Testbed.}
Our testbed is a four-node cluster,
    with each node equipped with eight NVIDIA H200 GPUs (141\,GB HBM3e each),
    two 48-core Intel Xeon Platinum 8468 CPUs, and 1.8\,TiB of available host DRAM.
Each CPU forms a NUMA domain with 105\,MiB of last-level cache (LLC).
The GPUs are interconnected via NVLink and connected to the host through four PCIe 5.0 $\times$16 uplinks,
    each shared by two GPUs and their associated NICs.
The nodes are interconnected via InfiniBand NDR, with eight 400\,Gb/s NICs per node.

\para{Baselines.}
We compare \sys against three distributed KV caching systems on SGLang~\cite{sglang} v0.5.22.
\emph{Mooncake}~\cite{mooncake}, Moonshot AI's KV store for Kimi~\cite{kimi},
    centralizes metadata to manage KV placement and track locations across nodes.
\emph{LMCache}~\cite{lmcache} and \emph{FlexKV}~\cite{flexkv} (Tencent Cloud's production KV cache)
    run in peer-to-peer mode,
    where each node manages its local CPU cache and fetches remote blocks on demand.
For strong baselines,
    all three enable inter-request remote prefetching under SGLang's \texttt{wait\_complete} policy
    (waiting for remote fetches to finish before scheduling)
    and hardware-tuned Strata GPU-assisted I/O~\cite{strata} to overlap local CPU-to-GPU loads with compute.
\sys requires neither mechanism,
    streaming both local (via RDMA loopback) and remote cached KV states directly into GPU memory.

\begin{table}[t]
    \centering
    \footnotesize
    \renewcommand{\arraystretch}{0.92}
    \setlength{\tabcolsep}{5pt}
    \begin{tabular}{lrrr}
        \toprule
        \textbf{Metric} & \textbf{Agent} & \textbf{Conversation} & \textbf{RAG} \\
        \midrule
        Sessions / Documents & 2,819 & 10,000 & 906 \\
        Num requests & 185,312 & 91,776 & 26,024 \\
        Avg. input len & 34,697 & 6,354 & 61,965 \\
        Avg. output len & 38.7 & 280 & 7.9 \\
        \bottomrule
    \end{tabular}
    \caption{Workload statistics.}
    \label{tab:workloads}
\end{table}

\para{Workloads.}
We evaluate three workloads spanning distinct KV access patterns (Table~\ref{tab:workloads}).
\textbf{Agent} samples software engineering trajectories from NVIDIA Open-SWE-Traces~\cite{open_swe_traces}
    with long histories, frequent tool calls, and large incremental inputs.
\textbf{Conversation} uses human--LLM dialogues from ShareGPT~\cite{sharegpt}
    with growing contexts, short user prompts, and longer responses.
\textbf{RAG} combines LooGLE~\cite{loogle} and NarrativeQA~\cite{narrativeqa},
    where independent queries share long document prefixes and generate short answers.

To model steady-state serving,
    we pre-populate the CPU cache with active sessions or documents and sweep load via Poisson arrivals.
Agent varies new-session arrival rate while preserving turn dependencies,
    whereas Conversation and RAG vary request arrival rate (with 60\,s think time between Conversation turns~\cite{strata}).
\begin{figure*}[t]
    \centering
    \includegraphics[width=0.76\textwidth]{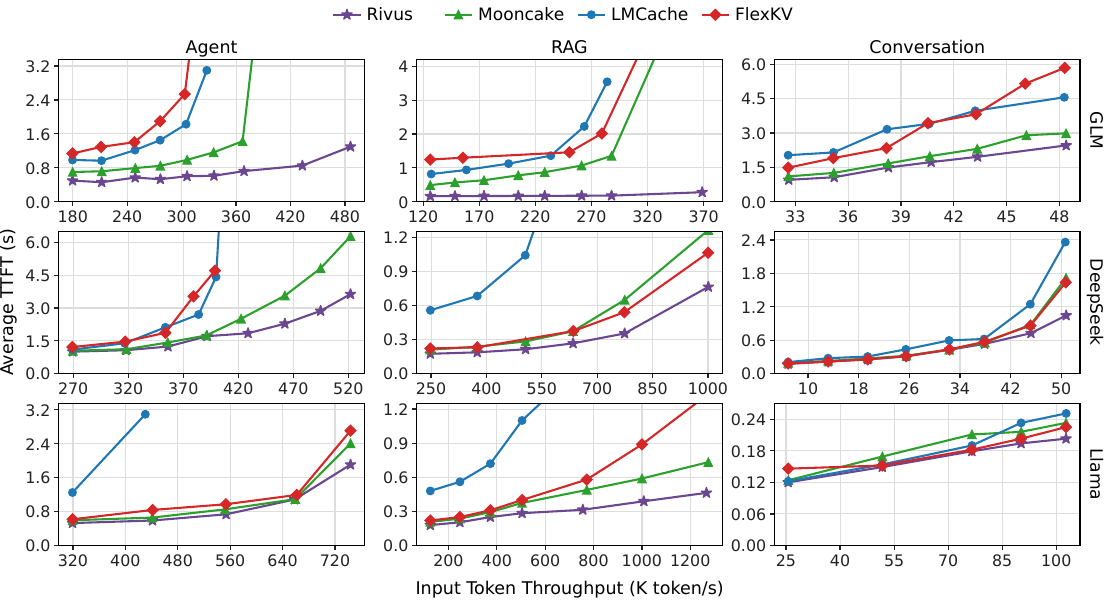}
    \caption{End-to-end performance in disaggregated serving across three models, three workloads, and varying request arrival rates.}
    \label{fig:e2e_perf}
\end{figure*}
\para{Models.}
Our evaluation covers three open-source LLMs with distinct KV cache characteristics,
    namely GLM-5.3~\cite{glm5} (744B) with a moderate KV cache under sparse attention (DSA~\cite{deepseek_v32}),
    DeepSeek-V4-Pro~\cite{deepseek_v4} (1.6T) with a compressed KV cache under hybrid compressed attention (CSA and HCA),
    and Llama 4 Maverick~\cite{llama4} (400B) with a large grouped-query attention (GQA) KV cache.
Their KV footprints are 52.7, 4.9, and 96\,KiB per token, respectively.
All models use FP8 KV cache with tensor parallelism of 8 (TP=8).
Under TP=8,
    Llama shards KV heads across GPU ranks,
    whereas GLM and DeepSeek keep a single copy in CPU memory and replicate KV states across GPU ranks,
    so all evaluated systems transfer one copy into GPU memory and replicate it across ranks over NVLink.

\subsection{End-to-End Performance}
\label{sec:e2e}
\para{Disaggregated serving.}
Figure~\ref{fig:e2e_perf} shows how average TTFT scales with input token throughput (including cached prefixes)
    as we increase the request arrival rate across all nine model--workload combinations in disaggregated serving.
To match compute demands,
    we allocate two prefill and two decode nodes (2P+2D) for the prefill-heavy Agent and RAG workloads,
    and one prefill with three decode nodes (1P+3D) for Conversation.
On the two-prefill Agent and RAG workloads,
    baselines use SGLang's cache-aware router with a balance threshold of 1.5,
    while \sys uses 1.0 (load-balanced, LB) because it does not rely on cache affinity.
On Conversation,
    prefill routing is not needed since only one prefill node serves all requests.
We analyze routing sensitivity later in this section.
Across all settings,
    \sys delivers lower TTFT at matched throughput and higher throughput at matched TTFT.

In our primary \textbf{Agent} workload,
    multi-turn histories overflow HBM and shift substantial KV traffic to remote CPU caches.
For GLM,
    \sys sustains up to 1.46$\times$, 2.08$\times$, and 2.47$\times$ higher throughput at the same TTFT (1.0--1.2\,s)
    than Mooncake, LMCache, and FlexKV, respectively,
    while cutting TTFT by 1.4--5.1$\times$ at matched throughput.
The relative margins narrow on the other two models for distinct architectural reasons.
DeepSeek's compressed KV cache (4.9\,KiB per token) shrinks cross-node transfer volume under light load,
    yet \sys still delivers 1.12--1.37$\times$ higher throughput at 2.5--3.6\,s TTFT as load increases.
Llama's smaller parameter footprint leaves more HBM for L1 and raises local hit rates,
    narrowing the low-load gap against Mooncake and FlexKV.
Under higher load,
    \sys still lowers TTFT by up to 21--30\% over those two baselines
    and delivers 2.10$\times$ higher throughput than LMCache at 1.5\,s TTFT.

In \textbf{RAG},
    the advantage widens because queries combine very long shared documents with short outputs,
    making serving strictly prefill-bound with nearly 99\% cache hits.
With remote KV loading dominating request latency,
    \sys keeps GLM TTFT within 0.16--0.28\,s across the entire load range,
    staying below every baseline's lowest TTFT and reducing TTFT by 3.0--19.9$\times$ at matched throughput.
Consistent gains appear on DeepSeek,
    where \sys delivers 1.22--3.13$\times$ higher throughput at 0.4--0.6\,s TTFT across all three baselines.
For Llama,
    it sustains 1.85$\times$ and 2.12$\times$ higher throughput over Mooncake and FlexKV at 0.40--0.46\,s TTFT,
    while staying below LMCache's minimum TTFT with 2.7--3.9$\times$ lower latency at matched throughput.

\textbf{Conversation} represents the opposite regime,
    where shorter prompts and longer responses make prefills light and shift the cluster bottleneck to decode workers.
Even when decode capacity caps overall throughput,
    eliminating remote loading delays still reduces average TTFT at matched throughput across all three models.
On GLM,
    \sys reduces TTFT by 11--23\% compared with Mooncake and by 1.6--2.4$\times$ compared with LMCache and FlexKV.
Under high load across all baselines,
    it also reduces TTFT by up to 1.57--2.28$\times$ on DeepSeek and by 10--19\% on Llama.

\begin{figure}[t]
    \centering
    \includegraphics[width=0.84\columnwidth]{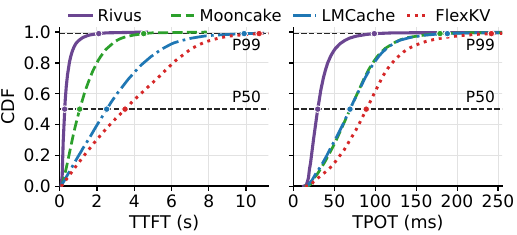}
    \caption{TTFT and TPOT distributions in colocated serving.}
    \label{fig:coloc_cdf}
\end{figure}
\begin{figure*}[t]
    \centering
    \begin{minipage}[b]{0.205\textwidth}
        \centering
        \includegraphics[width=\linewidth, height=1.22in, keepaspectratio]{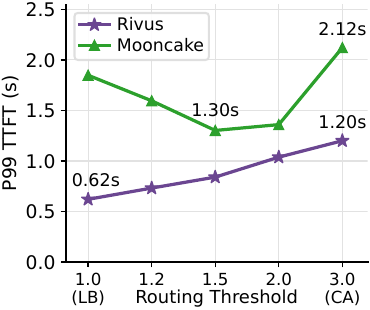}
        \vspace{0.45em}
        \caption{Tail TTFT across routing policies.}
        \label{fig:routing_sweep}
    \end{minipage}
    \hfill
    \begin{minipage}[b]{0.76\textwidth}
        \captionsetup{type=figure}
        \centering
        \begin{subfigure}[b]{0.31\linewidth}
            \centering
            \includegraphics[width=\linewidth, height=1.22in, keepaspectratio]{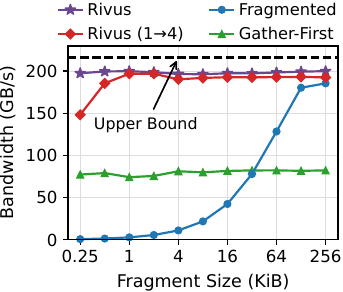}
            \caption{Transfer bandwidth.}
            \label{fig:bandwidth}
        \end{subfigure}
        \hfill
        \begin{subfigure}[b]{0.68\linewidth}
            \centering
            \includegraphics[width=\linewidth, height=1.22in, keepaspectratio]{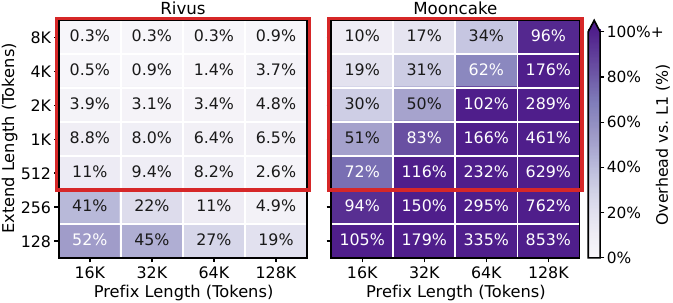}
            \caption{Remote CPU vs.\ local GPU (\sys vs.\ Mooncake).}
            \label{fig:remote_heatmap}
        \end{subfigure}
        \vspace{-0.3em}
        \caption{KV transfer performance. (a) Eight-NIC bandwidth. (b) Remote vs.\ local latency.}
        \label{fig:transfer_eval}
    \end{minipage}
\end{figure*}
\para{Colocated serving.}
We next examine whether \sys retains its gains in colocated prefill--decode serving,
    running our representative Agent workload on GLM at the peak arrival rate from the disaggregated evaluation.
Figure~\ref{fig:coloc_cdf} plots the TTFT and time-per-output-token (TPOT) distributions,
    where \sys reduces P50 TTFT by 4.0--13.1$\times$ and P99 TTFT by 2.2--5.1$\times$ compared with the three baselines.
Unlike disaggregated serving,
    where dedicated decode nodes isolate token generation from prefill-side KV loading delays,
    colocated workers interleave prefill and decode iterations on the same GPUs.
In the baselines,
    unhidden two-stage remote fetches prolong prefill iterations and stall the shared serving loop,
    delaying interleaved decode steps.
By streaming remote KV layers directly in overlap with forward computation,
    \sys keeps prefill iterations short
    and cuts P50 TPOT by 2.3--3.0$\times$ and P99 TPOT by 1.8--2.4$\times$.
\para{Performance across routing policies.}
To examine how routing interacts with remote KV access,
    we sweep cache-affinity thresholds on GLM under a moderate-load Agent workload against our strongest baseline, Mooncake,
    so that both prefix locality and load imbalance visibly affect tail latency.
We evaluate under colocated serving rather than 2P+2D
    so that all four nodes, rather than only two prefill nodes, act as routing candidates.
SGLang's cache-aware router dispatches each request to the node with the longest cached prefix,
    switching to the least-loaded worker once the ratio of busiest-to-lightest worker load exceeds a threshold.
We sweep this threshold from 1.0 (load-balanced, LB) to 3.0 (cache-affine, CA).

Figure~\ref{fig:routing_sweep} plots P99 TTFT across routing thresholds,
    where Mooncake exhibits a U-shaped curve.
At 1.0 (LB),
    distributing requests to idle workers triggers frequent remote hits and inflates P99 TTFT to 1.85\,s.
At 3.0 (CA),
    tolerating higher load imbalance on cache-holding nodes induces queuing delays and pushes P99 TTFT to 2.12\,s.
In contrast,
    \sys eliminates the left side of this tradeoff.
It reaches its lowest P99 TTFT (0.62\,s) at 1.0 (LB),
    3.0$\times$ lower than Mooncake under LB and 2.1$\times$ lower than Mooncake's optimum.
Raising the threshold toward CA increases \sys's P99 TTFT to 1.20\,s as load concentrates on cache-holding nodes,
    though \sys remains 1.8$\times$ faster than Mooncake because shorter prefills drain queues faster.
Because coalesced direct streaming brings remote loading close to local access speed,
    spilling to idle workers adds little penalty,
    making load-balanced routing optimal without threshold tuning.
\subsection{KV Cache Transfer Performance}
\label{sec:transfer}
\para{Transfer bandwidth under fragmentation and fan-out.}
We evaluate aggregate remote CPU-to-GPU transfer bandwidth using all eight NICs per node, starting with a two-node 1$\to$1 setup.
In representative LLMs,
    one token's per-layer KV state occupies 1--4\,KiB in BF16.
Fragment sizes span 0.25\,KiB to 256\,KiB to cover diverse parallelism settings,
    cache precisions, and page granularities.
Our baselines include \emph{Fragmented},
    which posts a separate RDMA operation per fragment,
    and \emph{Gather-First},
    which copies scattered fragments into a contiguous host buffer before transmission.
Contiguous RDMA transfers set an empirical \emph{Upper Bound} of 216.3\,GB/s,
    capped by the four shared PCIe uplinks on our testbed.
Under concurrent source sharing (\sys~1$\to$4),
    a single source node streams KV blocks simultaneously to its local GPUs via RDMA loopback and three remote nodes.

Figure~\ref{fig:bandwidth} shows that \sys maintains 196.3--200.0\,GB/s throughout the 1$\to$1 sweep,
    reaching 90.7--92.5\% of the contiguous upper bound regardless of fragment size.
By contrast,
    \emph{Fragmented} collapses to 0.7--42.4\,GB/s at 0.25--16\,KiB under per-operation RDMA overhead,
    and \emph{Gather-First} plateaus at 74.2--82.2\,GB/s because it serializes gathering and RDMA transmission.
Pipelining cache-resident gathering with RDMA writes gives \sys 2.4--2.7$\times$ higher bandwidth than \emph{Gather-First}.
Under concurrent 1$\to$4 fan-out,
    \sys achieves 190.3--196.9\,GB/s for 1--256\,KiB fragments,
    retaining over 95\% of its 1$\to$1 throughput and splitting egress bandwidth evenly among all four targets at about 50\,GB/s each.
Multi-target scheduling thus adds minimal data-plane overhead.
Throughput drops only at sub-kilobyte fragments (148.2--185.6\,GB/s at 0.25--0.5\,KiB),
    where per-fragment bookkeeping and fine-grained reads under four concurrent streams shift the bottleneck to CPU gathering.

\begin{figure*}[t]
    \centering
    \begin{minipage}[b]{0.69\textwidth}
        \captionsetup{type=figure}
        \centering
        \begin{subfigure}[b]{0.49\linewidth}
            \centering
            \includegraphics[width=\linewidth, height=1.22in, keepaspectratio]{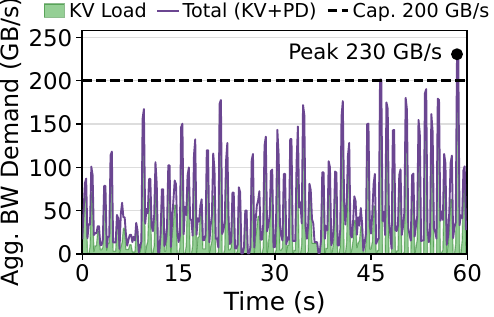}
            \caption{Source egress demand.}
            \label{fig:io_hotspot}
        \end{subfigure}
        \hfill
        \begin{subfigure}[b]{0.49\linewidth}
            \centering
            \includegraphics[width=\linewidth, height=1.22in, keepaspectratio]{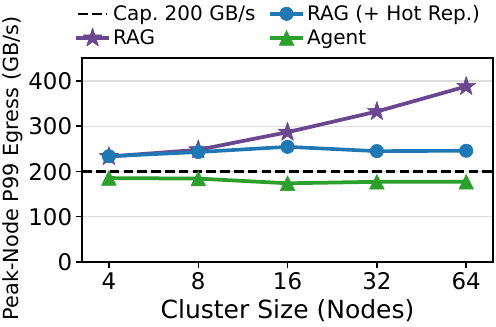}
            \caption{Cluster scalability.}
            \label{fig:scalability}
        \end{subfigure}
        \vspace{-0.3em}
        \caption{I/O scheduling and scalability. (a) Peak Agent egress. (b) 4--64 node P99 egress.}
        \label{fig:sched_scale}
    \end{minipage}
    \hfill
    \begin{minipage}[b]{0.29\textwidth}
        \centering
        \includegraphics[width=\linewidth, height=1.22in, keepaspectratio]{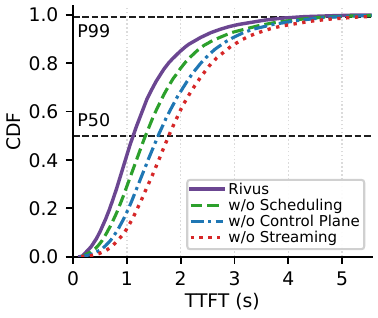}
        \vspace{1.25em}
        \caption{Component ablation.}
        \label{fig:ablation_cdf}
    \end{minipage}
\end{figure*}
\para{Remote CPU caching against local GPU caching.}
To test whether high transfer throughput translates into near-local prefill latency,
    this experiment compares two extremes on GLM where the prefix resides entirely in local GPU versus a remote node's CPU,
    measuring prefill latency including any unhidden loading overhead.
The sweep varies cached prefix lengths from 16K to 128K tokens
    against newly computed suffix lengths (extend lengths) from 128 to 8192 tokens.
We exclude the one-time metadata lookup (9.4--23.2\,ms for 16K--128K prefixes, mainly client-side hashing and serialization) to isolate data-plane overhead.
This lookup overlaps with scheduling when a request is queued, remains modest on an idle node,
    and is included in end-to-end TTFT results (\S\ref{sec:e2e}).

Figure~\ref{fig:remote_heatmap} shows that \sys brings remote cache access close to local GPU hits across most serving regimes.
The red box marks the typical 512--8192 extend region,
    spanning cache hit rates up to 99.6\% at a 128K prefix.
Within it,
    remote loading adds only 0.3--4.8\% latency at 2048--8192 extends (0.3--0.9\% at 8192)
    and stays within 2.6--11\% at 512--1024.
In contrast,
    Mooncake incurs 10--629\% overhead across the same region,
    reaching 96--629\% at a 128K prefix,
    because its cross-node transfer blocks prefill before GPU execution starts.
Moving upward,
    longer extends scale dense projection and FFN compute linearly,
    providing more compute window to hide the same KV transfer and pushing overhead toward zero at lower cache hit rates beyond the top of the heatmap.
At short extends (128--512),
    local prefill takes 64--93\,ms at 16K prefixes,
    exposing a fixed 78-layer control and scatter cost of up to 33.3\,ms and driving bottom-left overhead at 128--256 extends to 40.5--52.2\%.
Growing the prefix to 128K overlaps and amortizes this cost,
    cutting overhead to 2.6--19.0\%.
At long extends (2K--8K) where prefill already hides this fixed cost,
    long prefixes instead expose volume-proportional first-layer loading,
    which grows faster than GLM's sparse-attention prefill and raises overhead slightly.
Where these two opposing trends cross over (1K--2K extends),
    overhead becomes non-monotonic across prefix lengths.

\subsection{Scalability and Ablation}
\label{sec:analysis}
To dissect \sys's internal behavior under heavy cross-node KV traffic,
    we conduct the following analyses on our representative Agent workload with GLM under the peak disaggregated serving load from \S\ref{sec:e2e}.

\para{Scheduling effectiveness and scalability.}
Accurate bandwidth sizing begins with per-layer execution time prediction (\S\ref{sec:scheduling}).
Evaluated on unseen mixed batches spanning realistic serving shapes for our three models,
    \sys's per-layer timing model keeps mean absolute percentage error (MAPE) within 5.0--6.0\% per layer
    and 3.4--5.8\% for total forward time,
    within \sys's 1.3$\times$ bandwidth safety margin.

Figure~\ref{fig:io_hotspot} plots a 60\,s steady-state trace of aggregate egress demand on one source node,
    sampled in 200\,ms intervals.
Over the full 30-minute run,
    demand averages 50.7\,GB/s with a P99 of 171.1\,GB/s,
    exceeding the node's 200\,GB/s effective egress capacity (\S\ref{sec:transfer}) in only 0.21\% of intervals.
Pacing transfers rarely stalls the GPU,
    with waiting for subsequent KV layers accounting for 1.81\% of total prefill time (4.8\,ms per batch on average).
Egress capacity stays ahead of demand because coalesced direct streaming sustains near-peak bandwidth (200\,GB/s),
    while GPU prefill takes longer than KV loading so paced transfers consume only a fraction of available bandwidth.
Even at long contexts,
    compressed-KV models keep transfer sizes small,
    while dense-attention models spend longer in prefill and give transfers more time.

To evaluate I/O scheduling beyond four nodes,
    we feed four-node per-batch transfer traces into a simulator~\cite{mooncake,llumnix} scaling from 4 to 64 nodes
    under the same 200\,ms egress metric as Figure~\ref{fig:io_hotspot}.
Four-node simulated Agent egress closely matches live measurements, validating the simulator.
We focus on Agent and RAG, which place the heaviest KV transfer pressure on the cluster,
    whereas Conversation is decode-bound with much smaller prefixes.

Figure~\ref{fig:scalability} plots hottest-node P99 egress from 4 to 64 nodes and highlights two distinct scaling patterns.
Under Agent serving,
    hottest-node P99 egress stays within 174--185\,GB/s up to 64 nodes,
    because agentic trajectories are user-specific and rarely share prefixes across sessions,
    avoiding concurrent fan-in onto a single source.
P99 egress dips beyond four nodes,
    because with only two prefill nodes half of a node's KV loads are local and spike together with its own PD transfers,
    whereas larger clusters spread those loads among independent peers.
In contrast,
    RAG queries share a common document corpus under Zipfian popularity ($\alpha{=}1.0$),
    causing many concurrent requests to fetch the same hot documents from one node
    and driving hottest-node P99 egress to 388\,GB/s at 64 nodes, oversubscribing in 21.7\% of intervals.
Because \sys is orthogonal to cache placement,
    it pairs with lightweight hot-prefix replication.
Replicating the top 5\% hottest documents into prefill nodes' local host DRAM (\emph{RAG + Hot Rep.}) cuts 64-node P99 egress by 37\% to 246\,GB/s
    and lowers oversubscription by 8.5$\times$ to 2.6\%.
Hot-prefix replication integrates with global leaf-only eviction (\S\ref{sec:management}) via a per-block replica count at the master,
    protecting only the last surviving copy so extra replicas evict freely.

\begin{figure*}[t]
    \centering
    \begin{minipage}[b]{0.68\textwidth}
        \captionsetup{type=figure}
        \centering
        \begin{subfigure}[b]{0.48\linewidth}
            \centering
            \includegraphics[width=\linewidth, height=1.38in, keepaspectratio]{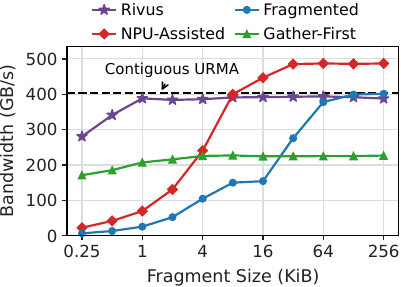}
            \caption{Transfer bandwidth.}
            \label{fig:ascend_transfer}
        \end{subfigure}
        \hfill
        \begin{subfigure}[b]{0.50\linewidth}
            \centering
            \includegraphics[width=\linewidth, height=1.28in, keepaspectratio]{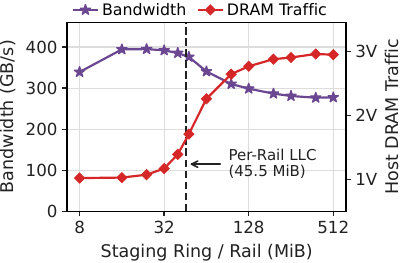}
            \caption{LLC-resident staging.}
            \label{fig:ascend_llc}
        \end{subfigure}
        \vspace{-0.3em}
        \caption{Data-plane evaluation on an eight-NPU Ascend 950DT node. (a) Bandwidth across fragment sizes. (b) Bandwidth and DRAM traffic (576\,B).}
        \label{fig:ascend_eval}
    \end{minipage}
    \hfill
    \begin{minipage}[b]{0.30\textwidth}
        \centering
        \includegraphics[width=\linewidth, height=1.28in, keepaspectratio]{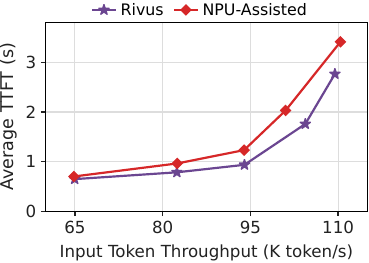}
        \vspace{1.05em}
        \caption{End-to-end colocated serving on Ascend 950DT.}
        \label{fig:ascend_e2e}
    \end{minipage}
\end{figure*}
This simulation isolates data-plane egress bandwidth rather than end-to-end TTFT.
At 64 nodes, the scaled Agent load (226\,req/s from 14.1\,req/s on four nodes) generates 600--700 metadata RPCs/s,
    which fits a single in-memory master and can shard by root prefix hash at larger scales.
Under pure load balancing,
    per-request source fan-in on the Agent trace grows from a mean of 3.8 (P99 of 4) at 4 nodes to 21.3 (P99 of 46) at 64 nodes.
\texttt{dst\_ring} HBM usage stays constant with source count,
    but high fan-in adds session-setup RPCs and ties \texttt{RestoreKVLayer} to the slowest source,
    which can be bounded by moderate cache affinity (Figure~\ref{fig:routing_sweep}) or session-scoped placement.

\para{Ablation study.}
Figure~\ref{fig:ablation_cdf} isolates each core mechanism in \sys against three ablated variants.
\emph{w/o Streaming} replaces pipelined coalesced direct streaming with gather-first serialization (\S\ref{sec:transfer}) before RDMA transmission.
\emph{w/o Control Plane} disables decoupled push preparation and reverts cross-node prefix-aware eviction (\S\ref{sec:management}) to default local LRU eviction.
\emph{w/o Scheduling} removes rate limits so KV loads, PD transfers, and offloads contend freely.

Removing each mechanism shifts the TTFT distribution rightward to a different degree.
\emph{w/o Streaming} causes the sharpest regression,
    pushing median TTFT up by 59.4\% (from 1.12 to 1.78\,s) and P99 TTFT by 26.7\% (to 5.26\,s),
    as serializing host-side gathering before RDMA transmission lowers effective bandwidth and delays layer arrival behind GPU prefill.
\emph{w/o Control Plane} produces the next largest shift,
    raising median TTFT by 41.4\% (to 1.58\,s) and P99 TTFT to 4.80\,s,
    reflecting the loss of both control-plane mechanisms.
Disabling decoupled push preparation stalls transfer launch on the critical path,
    while reverting to local LRU eviction orphans cross-node suffixes,
    wasting 22.4\% of cache capacity, lowering the cache hit rate by 2.6 percentage points (93.55\% to 90.93\%),
    and increasing prefill recomputation by 40.6\%.
\emph{w/o Scheduling} shifts the curve less steeply yet still inflates median TTFT by 20.3\% (to 1.34\,s) and P99 TTFT to 4.67\,s,
    since uncoordinated bursts let non-urgent transfers crowd out urgent ones even when aggregate demand stays below the 200\,GB/s capacity (Figure~\ref{fig:io_hotspot}).

\subsection{System Overhead}
\para{Resource footprint.}
On the host side,
    \sys pins six gather workers and one RDMA worker per rail, totaling 56 threads across the eight rails
    on cores disjoint from the inference engine.
These workers remain idle when no transfer is active,
    reusing underutilized CPU capacity during GPU-bound inference.
Each rail allocates a 12\,MiB staging ring,
    totaling 96\,MiB per node or 48\,MiB per NUMA domain,
    which fits within half of each Xeon 8468's 105\,MiB LLC to preserve DDIO residency
    and accounts for less than 0.01\% of host DRAM.
I/O scheduling (\S\ref{sec:scheduling}) requires no dedicated threads,
    as per-batch demand estimation (Algorithm~\ref{alg:bandwidth}) takes 0.2\,ms on the batch-loading path
    and bandwidth enforcement runs inline inside each RDMA worker.

On the GPU side,
    fused restoration (\S\ref{sec:streaming}) allocates a four-slot ring (\texttt{dst\_ring})
    holding one layer of a batch's cached prefix per slot,
    bounded by $4/L$ of the GPU KV pool (L1) for an $L$-layer model since active batches fit in L1.
Because participating sources write into disjoint slices of each slot,
    the ring size does not grow with source count,
    leaving only per-source synchronization flags (a few kilobytes) to scale.
With a 1M-token L1 pool across our models,
    the ring uses 0.33--2.7\,GiB per GPU, at most 2\% of H200's 141\,GB HBM3e.

\para{Execution interference.}
While Figure~\ref{fig:remote_heatmap} captures receiver-side overhead,
    we isolate sender-side interference by comparing quiet local prefill and decode execution
    against execution under concurrent full-rate outbound streaming to remote peers.
Under this worst-case I/O load,
    decode TPOT increases by at most 0.4\%,
    while prefill latency increases by 3.8--7.7\% across all three models and the same prefix--extend shapes (\S\ref{sec:transfer}).
Prefill involves frequent CPU--GPU interaction for dynamic batch metadata and kernel launches,
    so sustained host-memory and PCIe traffic introduces minor contention.
Decode executes inside CUDA Graphs with minimal CPU involvement,
    keeping TPOT nearly unchanged.

\subsection{Hardware Generality}
\label{sec:ascend}
To test whether coalesced direct streaming generalizes beyond x86--NVIDIA platforms,
    we port \sys's data plane onto a bare-metal Huawei Atlas 850E node
    with two 96-core Kunpeng 950 ARM64 CPUs and eight Ascend 950DT NPUs interconnected over UnifiedBus (UB).
Using UB's user-space Unified Remote Memory Access (URMA) transport,
    \sys preserves its source-driven streaming pipeline via host-initiated URMA writes
    without consuming NPU compute.

\para{Transfer bandwidth under fragmentation.}
We repeat the 0.25--256\,KiB fragment sweep from \S\ref{sec:transfer} over URMA with a 32\,MiB staging ring per rail,
    where contiguous URMA writes reach 402.6\,GB/s (50.3\,GB/s per NPU).
Alongside \emph{Gather-First} and \emph{Fragmented} URMA writes,
    we include \emph{NPU-Assisted},
    a Strata-style accelerator-side baseline~\cite{strata} backed by MemFabric's copy kernel
    that uses four NPU vector cores to gather scattered host pages directly over UB.

Figure~\ref{fig:ascend_transfer} shows that \sys sustains 383.9--393.9\,GB/s (95.4--97.8\% of contiguous URMA) across 1--256\,KiB fragments,
    outperforming \emph{Gather-First} (171.0--226.9\,GB/s) by 1.64--1.87$\times$ over the full 0.25--256\,KiB sweep
    and \emph{Fragmented} (6.6--154.2\,GB/s at 0.25--16\,KiB) by 2.5--42.7$\times$.
Below 1\,KiB,
    per-fragment traversal saturates ARM64 CPU gathering against the 402.6\,GB/s link,
    lowering \sys to 341.1\,GB/s at 0.5\,KiB and 280.5\,GB/s at 0.25\,KiB.
By contrast,
    \emph{NPU-Assisted} depends sharply on fragment size.
At 0.25--4\,KiB,
    per-transfer UB issue overhead limits it to 22.5--240.4\,GB/s, 1.6--12.5$\times$ below \sys.
At 16--256\,KiB on an idle NPU,
    direct UB reads bypass URMA protocol framing and reach 446.6--487.0\,GB/s,
    at the cost of occupying NPU vector cores during transfer.

\para{Impact of LLC-resident staging.}
Bare-metal access on this node exposes host memory-controller counters unavailable on our containerized H200 cluster,
    allowing us to directly verify how LLC-resident staging bounds host DRAM traffic (\S\ref{sec:streaming}).
We sweep \sys's per-rail staging ring from 8 to 512\,MiB on 576\,B fragments
    (one per-layer FP8 token under DSA~\cite{deepseek_v32}),
    rotating cold source pages across iterations and normalizing measured DRAM traffic to transferred volume $V$.
Ideal LLC residency incurs $1.0V$ (source reads only),
    whereas full DRAM spilling reaches $3.0V$.

Figure~\ref{fig:ascend_llc} shows three regimes around the 45.5\,MiB per-rail LLC boundary.
At 8\,MiB,
    the ring stays inside the LLC ($1.02V$),
    yet shallow buffering limits pipeline overlap and caps URMA bandwidth at 339.2\,GB/s.
Within the 16--32\,MiB sweet spot,
    \sys peaks at 395.0\,GB/s with a 24\,MiB ring while holding host DRAM traffic to $1.03$--$1.17V$,
    eliminating 92--99\% of extra staging DRAM traffic.
Above 45.5\,MiB,
    dirty staging blocks evict to DRAM before URMA reads them,
    driving DRAM traffic from $1.71V$ at 48\,MiB to $2.95$--$2.96V$ at 384--512\,MiB
    and cutting bandwidth by 118.3\,GB/s to 276.7\,GB/s.

\para{End-to-end serving.}
To fit the node's HBM capacity,
    we evaluate colocated Agent serving with Qwen3-235B-A22B~\cite{qwen3} (BF16, TP=8),
    comparing \sys over URMA (for both loads and offloads) against SGLang's native HiCache backed by \emph{NPU-Assisted}.

Figure~\ref{fig:ascend_e2e} shows that \sys reduces average TTFT by 7.5--24.0\% across 65--110\,K\,token/s,
    cutting TTFT from 1.23 to 0.94\,s at 94\,K\,token/s and from 3.41 to 2.76\,s near saturation.
Although \emph{NPU-Assisted} reads exceed URMA on an idle NPU at coarse granularities (Figure~\ref{fig:ascend_transfer}),
    concurrent loading contends with forward kernels and collective communication for vector cores,
    whereas \sys streams layers asynchronously from underutilized host CPUs.
On this single node,
    all host hits are local (L2), so the margin is narrower than in multi-node L3 serving (\S\ref{sec:e2e}).
Across multi-node UB clusters, however,
    the same URMA path extends directly to remote L3 pools where local accelerator-assisted I/O no longer applies (\S\ref{sec:inefficiencies}).

\section{Related Work}
\label{sec:relatedwork}

\para{Distributed KV caching systems.}
Mooncake~\cite{mooncake}, LMCache~\cite{lmcache}, FlexKV~\cite{flexkv}, InfiniStore~\cite{infinistore}, MemServe~\cite{memserve}, and KVDirect~\cite{kvdirect}
    expand cross-node prefix reuse via centralized stores or peer-to-peer pooling,
    while SYMPHONY~\cite{symphony} uses advisory prefetching and CacheBlend~\cite{cacheblend} selectively recomputes non-prefix chunks.
Conventional pooled stores still stage remote blocks in local host DRAM before GPU loading,
    exposing network and staging overhead when prefetch windows are short.
\sys instead streams fragmented KV layers directly from remote DRAM to destination GPUs in overlap with forward execution.

\para{Fragmented I/O optimization.}
Paged KV layouts fragment transfers and underutilize interconnects.
LMCache~\cite{lmcache} aggregates pages across layers,
    NIXL~\cite{nixl} offers descriptor-based GPUDirect RDMA across tiers,
    and CachedAttention~\cite{cachedattention}, Strata~\cite{strata}, and DirectKV~\cite{directkv} overlap local host-to-GPU loads with compute.
Cornflakes~\cite{cornflakes}, IDIO~\cite{idio}, and Blink~\cite{blink} study NIC scatter-gather, DDIO residency, and SmartNIC offloading.
These systems either target local paths or specialized hardware, or sacrifice cross-node layer-wise overlap,
    whereas \sys pipelines CPU coalescing, RDMA streaming, and GPU unpacking per layer on commodity servers.

\para{LLM serving scheduling.}
Beyond load-only routing~\cite{zhong2024distserve},
    Preble~\cite{srivatsa2025preble} and LMetric~\cite{lmetric} co-optimize prefix locality and load balance,
    Preble and Mooncake~\cite{mooncake} replicate hot prefixes,
    and Strata~\cite{strata} paces loading with batch compute.
By bringing remote hits near local GPU cache speed,
    \sys eases locality--load tradeoffs and stays orthogonal to hot-prefix replication, advisory prefetching~\cite{symphony}, and batch scheduling.

\section{Conclusion}
\label{sec:conclusion}
As agentic and long-context serving stretches KV cache beyond GPU memory,
    the gap between local and remote CPU hits has forced clusters into a costly locality--load tradeoff.
We show that this gap stems not from hardware limits,
    but from passive receiver-driven retrieval exposing fragmentation and host staging on the prefill critical path.
\sys closes this gap through an active, source-driven architecture combining coalesced direct streaming,
    layer-paced I/O scheduling, and a global cache control plane.
By letting clusters harvest remote host DRAM at nearly local GPU speed while keeping shared links balanced,
    \sys simplifies serving orchestration and lowers the cost of context-heavy LLM deployments.

\bibliographystyle{plain}
\bibliography{refs}
\end{document}